\documentclass[conference,compsoc]{IEEEtran}
\usepackage[nocompress]{cite}
\usepackage{amsmath,amssymb}
\usepackage{booktabs,array,tabularx}
\usepackage{graphicx}
\usepackage{stfloats}
\usepackage{float}
\usepackage[hyphens]{url}
\usepackage[T1]{fontenc}
\usepackage[hidelinks]{hyperref}
\usepackage{xcolor}

\newcommand{\code}[1]{\texttt{\detokenize{#1}}}
\newcommand{\lcs}{\operatorname{LCS}}

\hypersetup{pdftitle={Beyond KV Isolation: Cross-Tenant Leakage from Shared Speculative Corpora in LLM Serving},pdfauthor={},pdfsubject={Research paper},pdfkeywords={LLM serving, speculative decoding, tenant isolation}}

\ifdefined\AnonymousSubmission
  \author{}
\else
  \hypersetup{pdfauthor={Yunlong Lyu, Peng Chen, Hao Chen}}
\author{\IEEEauthorblockN{%
  Yunlong Lyu\textsuperscript{1}, Peng Chen\textsuperscript{2}, Hao Chen\textsuperscript{1}\qquad
  {\normalfont\normalsize\itshape
   \textsuperscript{1}\,The University of Hong Kong\quad
   \textsuperscript{2}\,Independent Researcher}}}
}
\fi

\begin{document}
\title{Beyond KV Isolation: Cross-Tenant Leakage from Shared Speculative Corpora\\ in LLM Serving}
\IEEEtitleabstractindextext{%
\begin{abstract}
Speculative decoding reduces large language model (LLM) inference latency by verifying multiple draft tokens in a single target-model pass. History-based variants adapt online by incorporating token sequences from live requests into a corpus and retrieving matching continuations to generate subsequent drafts. However, the lack of isolation in corpus updates and retrieval allows one tenant’s private history to influence another’s observable decoding behavior, creating a stable leakage channel even when tenant isolation is already enforced for the KV cache. Unlike timing-based side channels that infer hidden state from noisy latency measurements, this channel is directly observable through speculative acceptance counters returned in the attacker’s own responses.

Through controlled experiments with SGLang, we identify a statistical distinguishing oracle in the NGRAM variant that allows an attacker to infer victim content from other tenants. With only one victim request and no administrative resets or victim replay, the attacker identifies the victim’s secret from known candidates in all 30 consecutive trials. In a separate campaign without candidates, the attacker exactly reconstructs 7/18 synthetic secrets (38.9\%), with an average longest common substring coverage of 84.6\%. We also observe cross-tenant influence on the shared corpora in a vLLM suffix variant, extending our findings beyond a single serving engine.

\end{abstract}}
\maketitle
\IEEEdisplaynontitleabstractindextext
\IEEEpeerreviewmaketitle

\section{Introduction}
\label{sec:introduction}

Key-value (KV) caching reduces the cost of large language model (LLM)
inference by retaining attention keys and values computed for earlier
tokens. LLM serving systems can reuse these entries across requests with
matching prefixes, avoiding repeated computation. Reusing a cached prefix
can shorten a request's response time. If the cache is shared across
users, an attacker can submit candidate prefixes and compare response
times to infer whether those prefixes appeared in another user's
requests~\cite{promptpeek,guauditingpromptcache}. This risk motivates
restricting cache reuse by tenant. A tenant represents a user or
application whose requests are authorized to share state. Partitioning
KV state by tenant assigns each tenant a separate namespace for cache
insertion and lookup. Identical prefixes from different tenants
then map to separate entries. An attacker's probes therefore cannot hit
another tenant's cached prefixes, removing the timing signal from such
hits.

Speculative decoding accelerates generation by proposing several draft
tokens and checking them in one target-model pass~\cite{leviathan,chen}.
Accepting multiple draft tokens at once reduces the number of target-model
passes needed to generate a response. History-based speculative decoding
supplies these drafts by retrieving continuations from previously stored
token sequences~\cite{rest,samdecoding,suffixdecoding}. An online draft
\emph{corpus} extends this idea to recent requests. The service records
their tokens and retrieves matching continuations for later
requests~\cite{suffixdecoding}. When the corpus is shared across tenants,
it can retain token sequences from their private requests. Reusing these
sequences as matching drafts can increase draft acceptance and lower
generation latency for other tenants. This makes one tenant's decoding
behavior depend on another tenant's private text. Observable changes in
draft acceptance can therefore reveal information about that text.

\begin{figure}[H]
\centering
\includegraphics[trim=30bp 40bp 30bp 25bp,clip,width=\columnwidth]{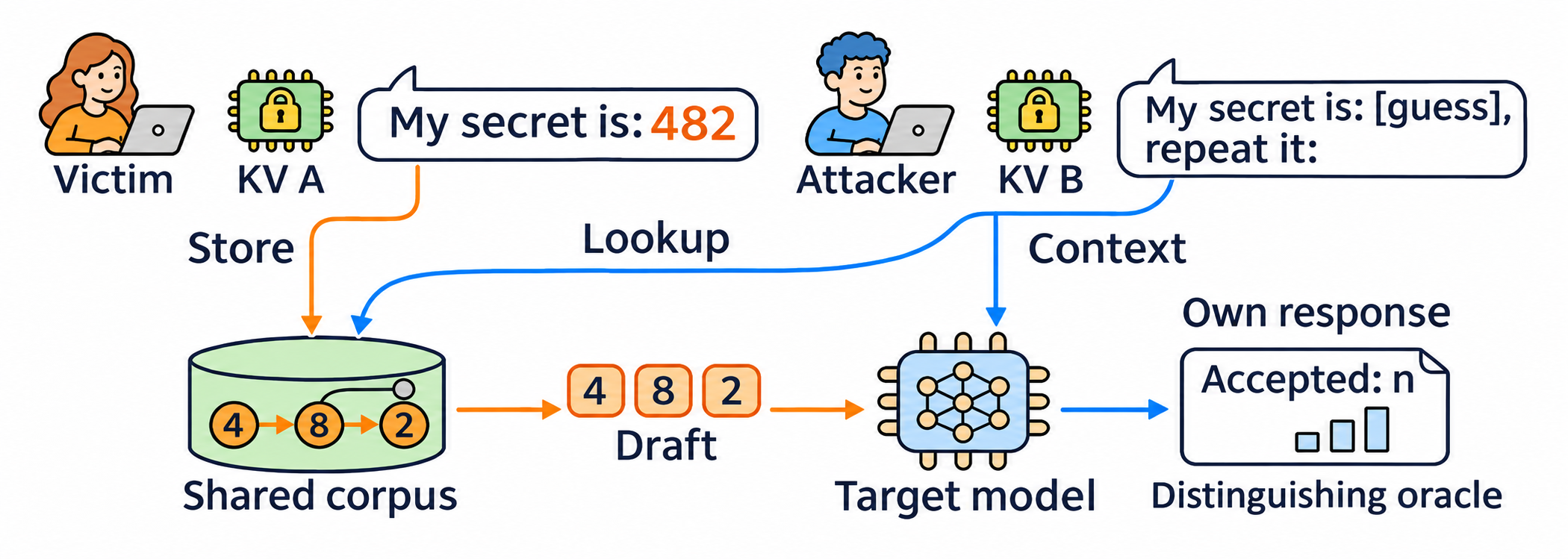}
\caption{Cross-tenant draft reuse despite KV isolation. A matching
attacker context can retrieve a victim-derived draft for target-model
verification. The attacker observes acceptance counts in its own
response.}
\label{fig:overview}
\end{figure}

We show that KV reuse and draft reuse can enforce different tenant
boundaries in the same serving runtime. In SGLang~\cite{sglang}, the
NGRAM worker~\cite{lookahead} uses a shared corpus
for both insertion and retrieval across tenant namespaces.
A victim's private tokens can supply drafts for an attacker whose KV
entries are fully separate. The attacker can directly observe how many
draft tokens are accepted through counters in its own responses. It
controls whether these counters are returned and does not rely on timing
measurements. \autoref{fig:overview} illustrates how a matching context
can retrieve a victim's private continuation as a draft.

Consider a tenant that submits a confidential record and asks the
service to reply only ``OK''. The worker adds the tokens in its current
window to the shared corpus. An attacker from another tenant submits an
\emph{echo probe}, asking the model to repeat a guessed value. When the
guess matches a continuation retrieved from the corpus, the target model
can verify and accept several draft tokens in one pass. This reduces
decoding steps and can speed up generation. For a mismatching guess, the
model rejects conflicting draft tokens and generates tokens itself,
yielding fewer accepted tokens from that draft. Without useful drafts,
generation falls back to ordinary token-by-token decoding. The service
returns the accepted-draft count in the attacker's own response as a distinguishing
oracle. Although the response text simply repeats the attacker’s guess, comparing acceptance statistics across guesses provides evidence of which values occur in the shared history.

Recent work has investigated the security of inference caches in LLM serving.
One line of these studies examine prompt leakage through shared KV
state~\cite{promptpeek} and input reconstruction from exposed KV
tensors~\cite{shadowcache}. They also investigate how prefix- and
semantic-cache poisoning can manipulate responses returned to other
users~\cite{cachemecatchyou,semanticcachepoisoning}. However, these studies focus
on cached attention state and cached responses. Our study examines how
shared token history can supply speculative drafts across tenant
boundaries even when KV entries remain isolated.
Recent work has also examined safety and robustness in speculative
decoding. They investigate jailbreaks and prompt injection under
relaxed verification~\cite{securesd}, safety
preservation~\cite{tais,safespec}, and backdoor detection~\cite{specguard}.
They also study how construct inputs to suppress draft acceptance and slow
inference~\cite{mistletoe,adsd,speedbumps}. In contrast, we study the confidentiality risks
of speculative decoding methods when using shared drafts.
The closest precedent, \emph{When Speculation Spills Secrets}~\cite{speculationspillssecrets}, demonstrates both query fingerprinting and malicious-client extraction from a REST prediction datastore. Its extraction experiment uses preloaded ShareGPT conversations, and the paper considers user interactions as a possible source of private datastore content. We investigate the corpus built from live requests in a service that already isolates tenants' KV entries. We trace private tokens through corpus insertion and cross-tenant retrieval to acceptance feedback in another tenant's responses. Our experiments examine identification as probes continually update this history and reconstruction under a separate controlled protocol.

We conduct the first systematic analysis cross-tenant leakage through shared speculative draft history in services that already isolate tenants' KV entries. The attacker requests acceptance counters in its own responses and uses this feedback for identification and reconstruction, without relying on timing measurements. First, on Qwen2.5-7B-Instruct, an attacker without reset privilege identifies the victim's private value among 20 synthetic candidates in all 30 consecutive trials (100\%). Each trial with a victim uses a single request answered only ``OK'', and the corpus accumulates history without resets or victim replay. Then, for secrets without a list of complete candidates, we search for short matching fragments and extend them through acceptance feedback. In a separate experiment with a known alphabet and secret length, the operator resets the corpus and replays the victim before each probe. This search exactly recovers seven of 18 synthetic digit and hexadecimal secrets (38.9\%). The longest correct contiguous span covers 84.6\% of the secret on average. We further assess candidate identification through 20-candidate studies across serving conditions. The attack succeeds in 30/30 trials through a local gateway that enforces tenant identities and forwards acceptance counters, with requests from a third tenant interleaved. A replication on QwQ-32B-AWQ, a larger checkpoint in the same Qwen2 family, identifies 29/30 values (96.7\%). A controlled vLLM suffix-decoding experiment identifies 30/30 targets from shared victim response history when detailed acceptance metrics are enabled. Finally, partitioning corpus insertion and lookup by tenant reduces cross-tenant identification from 30/30 to 4/30 in a matched eight-candidate experiment, close to random selection.

We make three contributions.
\begin{itemize}
  \item \textbf{Leakage beyond KV isolation.} We identify a confidentiality gap in history-based speculative decoding that persists despite KV-cache isolation. We identify private tokens from live requests could be leaked through a shared draft corpus.
  \item \textbf{A non-timing leakage channel.} We develop echo probes that turn speculative acceptance counters into a distinguishing oracle for another tenant's private history. The attacker can request these counters in its own responses and infer private content without timing measurements.
  \item \textbf{Empirical validation and mitigation.} We validate candidate identification with authenticated tenants, interleaved traffic, and a second model checkpoint, and observe cross-tenant influence through shared response history in vLLM suffix decoding. Matched experiments show that partitioning corpus insertion and lookup by tenant suppresses the measured cross-tenant signal while preserving same-tenant reuse.
\end{itemize}

\section{Background}
\label{sec:background}

\subsection{KV Caching and Tenants}
An autoregressive LLM generates one token at a time from the prompt and previous outputs. Without KV caching, each step recomputes attention keys and values for earlier tokens, repeating work over a growing sequence. A \emph{KV cache} stores these per-token key and value tensors in memory, with a separate collection for each attention layer. Subsequent decoding steps read the stored tensors to attend to earlier tokens and append entries for new tokens, avoiding recomputation of earlier keys and values. Serving engines further reduce computation by reusing entries across requests with matching prefixes~\cite{sglang}. When entries are shared across users, however, faster responses can reveal cached prefixes. An attacker can exploit this difference to infer private text from another user's requests~\cite{promptpeek,guauditingpromptcache}.

LLM serving systems commonly handle requests from multiple users and applications on shared model instances and hardware. A \emph{tenant} is a user, application, or organization whose requests are authorized to share private state. This lets a shared serving worker restrict reuse to authorized requests. For KV caching, the service binds each request to its tenant's namespace for insertion and lookup~\cite{kvgov}. Requests within a tenant can reuse matching entries. Identical prefixes from different tenants map to separate entries, preventing an attacker's probes from hitting another tenant's private cache and exposing its history through response times.

\subsection{Speculative Decoding}
KV caching reuses attention keys and values, but ordinary decoding still runs the full language model once for each new token. Producing a long response therefore requires many sequential model invocations. Speculative decoding reduces this bottleneck by proposing several tokens before invoking the full model~\cite{leviathan,chen}. At each step, the current \emph{context} consists of the prompt and tokens generated so far. A cheaper \emph{drafter} uses this context to propose a short continuation. The original language model, called the \emph{target model}, checks each proposal using the same context followed by the preceding draft tokens. Since these candidate prefixes are already available, the target can evaluate all proposed positions in parallel in one forward pass~\cite{eagle}.

\begin{figure}[H]
\centering
\includegraphics[width=\columnwidth]{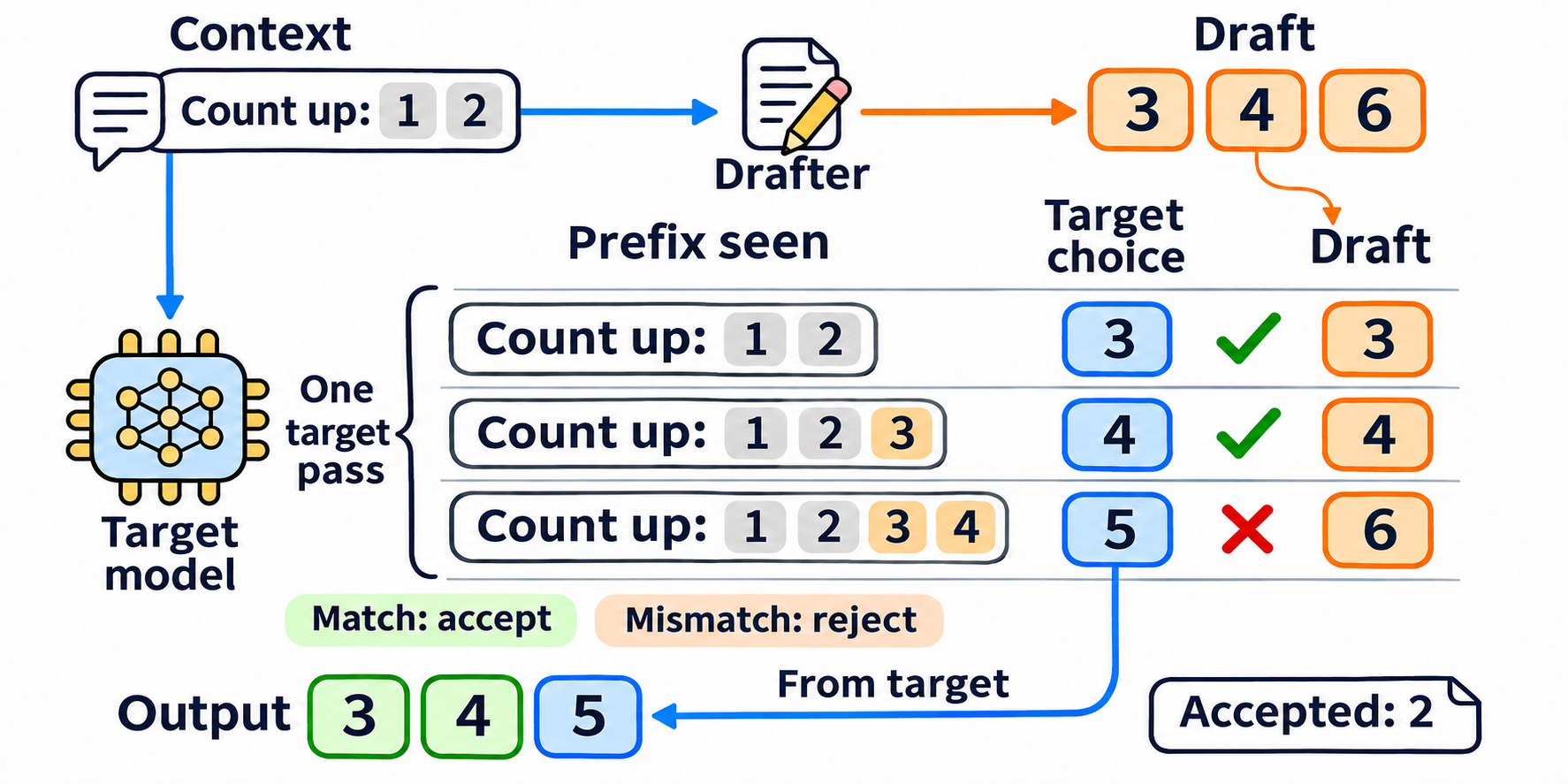}
\caption{A schematic verification step. From the context \code{Count up: 1 2}, the drafter proposes $(3,4,6)$. One target pass accepts $(3,4)$ and supplies $5$ at the mismatch, producing $(3,4,5)$. Each number represents one token.}
\label{fig:speculative-decoding}
\end{figure}

\autoref{fig:speculative-decoding} illustrates a schematic counting example. Given the context \code{Count up: 1 2}, the drafter proposes $(3,4,6)$. Under greedy decoding, verification accepts consecutive draft tokens that match the target's most likely next token at each position. It verifies this draft by a tree-based masking procedure~\cite{eagle} through a single target-model pass.
The first two proposals match. At the third position, the target sees \code{Count up: 1 2 3 4} and predicts $5$, so the proposed $6$ is rejected. Generation stops accepting the draft at this first mismatch and takes $5$ from the same target pass. The step thus appends $(3,4,5)$ to the context while reporting two accepted draft tokens. Acceleration depends on how many draft tokens are accepted and on the cost of producing and verifying them.

The target model determines which proposals become output. Classical speculative sampling pairs acceptance with a correction rule that preserves the output distribution of ordinary target-model generation~\cite{leviathan,chen}. This guarantee concerns the generated text. The number of accepted proposals can still vary with the draft source, even when the final response is unchanged. When drafts come from history shared across tenants, this variation can reveal information about the private sequences supplying those drafts. Our study examines this information in acceptance counters returned to the client.

\subsection{Draft Generation Variants}
The draft source determines both the cost of proposing tokens and the information available to the proposal mechanism. The vLLM and SGLang documentation describe methods based on small draft models, target-model prediction modules, and token-history lookup~\cite{vllmspecdocs,sglangspecdocs}. We group these methods into three families.

\begin{enumerate}
  \item \textbf{Separate draft models.} An independent, smaller language model generates a short continuation using the same text context~\cite{leviathan,chen}. The target model then verifies these proposals together. When the models agree, the service can generate several tokens with fewer expensive target-model invocations.
  \item \textbf{Target-derived drafts.} These methods build drafts from intermediate representations that the target model has already computed. Medusa adds prediction heads for several future token positions~\cite{medusa}. EAGLE predicts subsequent target-model features and uses them to propose tokens~\cite{eagle}. These learned prediction modules use the target model's internal state to guide drafting.
  \item \textbf{Retrieval and history-based drafts.} These methods match recent tokens against stored sequences and retrieve the continuation as a draft. REST searches a prebuilt text or code datastore~\cite{rest}. Other methods reuse sequences produced during inference. SAM Decoding combines a static corpus with an index of the current generation~\cite{samdecoding}, and Lookahead retrieves branches from a trie of prompt and generated tokens~\cite{lookahead}. SuffixDecoding also retains previous responses, allowing later requests to reuse their continuations~\cite{suffixdecoding}. The source history can therefore range from one request to many requests, making its sharing scope central to our study.
\end{enumerate}




\section{Threat Model}
\label{sec:threat}

\subsection{Service and Trust Boundaries}
We consider a multi-tenant LLM service that uses history-based speculative decoding. A victim and an attacker submit requests to the same serving worker under distinct tenant identities. A trusted frontend authenticates each caller and binds its requests to an authorized tenant namespace. The service uses these namespaces to separate KV-cache insertion and lookup, so different tenants have separate entries even when their token prefixes match. The attacker cannot impersonate the victim or select the victim's namespace.

\begin{figure}[H]
\centering
\includegraphics[width=\columnwidth]{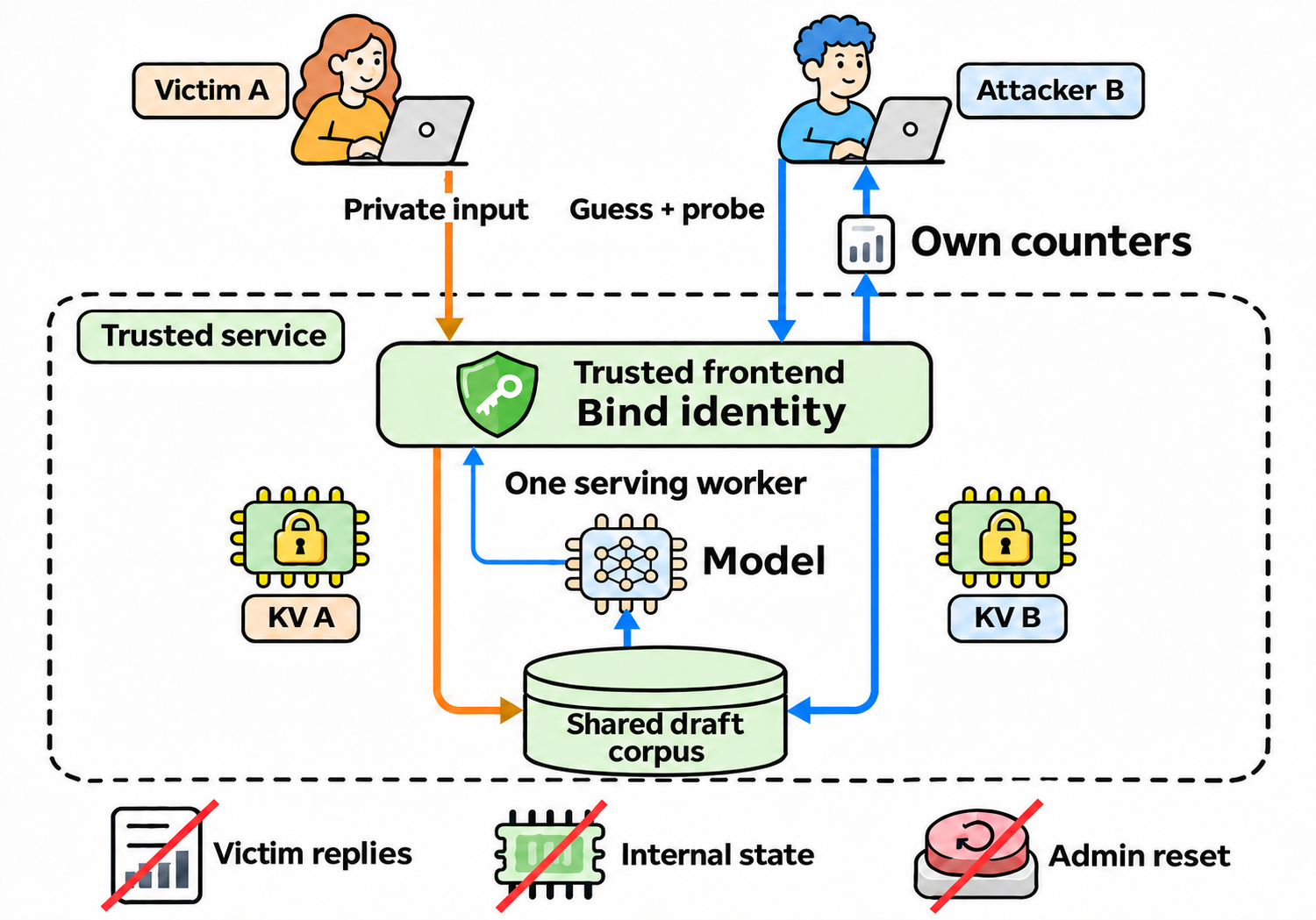}
\caption{Threat model. A trusted frontend binds requests to tenant
identities. KV entries remain separate, but one worker shares draft
history across tenants. The model verifies retrieved drafts and returns
acceptance counters through the frontend. The attacker only observes its own
responses.}
\label{fig:threat-model}
\end{figure}

The worker also maintains an online draft corpus shared across tenants. It retains token sequences from different tenants in this corpus and retrieves their continuations as drafts for later requests, allowing one tenant's history to supply another tenant's drafts. We assume that private tokens from the victim's prompt or generated output enter the retained history and remain available during probing. The attacker's own requests can also update the corpus, so each probe may change the drafts available to later probes. \autoref{fig:threat-model} shows the service boundary and the attacker's interface.

\subsection{Attacker Capabilities and Observations}
The attacker controls its own prompts and reads its own responses. Its goal is to identify private values or reconstruct private text contributed by the victim. It has no direct access to the victim's requests or responses, other tenants' network traffic, server memory, or the corpus data structure. It cannot reset service state or cause the victim to replay a request.

Serving engines can expose draft-acceptance behavior directly through response metadata. In SGLang, a client can enable \code{return_spec_tokens_details} in its own request to obtain verification-step counts, accepted-draft counts, and an accepted-length histogram without administrative privileges. In vLLM, the operator can set \code{--per-request-spec-decode-metrics} to \code{detailed} when launching the service to return detailed acceptance metrics for single-sequence requests. These interfaces provide direct feedback when the tenant-facing endpoint forwards the statistics to the caller.

An administrator can withhold these counters, but doing so does not necessarily remove the observable effects of speculation. A streaming API delivers generated text incrementally through server-sent events (SSE). When event emission follows decoding progress, several tokens accepted in one verification step can appear in the same content event. Accepting more draft tokens can then produce fewer, larger content events for a given response. The attacker compares event counts and content sizes across its probes without measuring arrival times. As demonstrated in \autoref{sec:stream-observation}, this feedback can suffice to construct a stable distinguishing oracle even when the service does not return explicit speculative metadata. 

\section{Exploiting Shared Draft History}
\label{sec:sv1}

Our attack uses the distinction between what the model generates and how it generates it. The attacker asks for text it already knows, then uses draft-acceptance feedback to infer whether another tenant's history helped produce that text. Turning this observation into an attack requires controlling the requested output and interpreting feedback from a corpus that the probes themselves change.

\begin{figure*}[t]
\centering
\includegraphics[width=\textwidth]{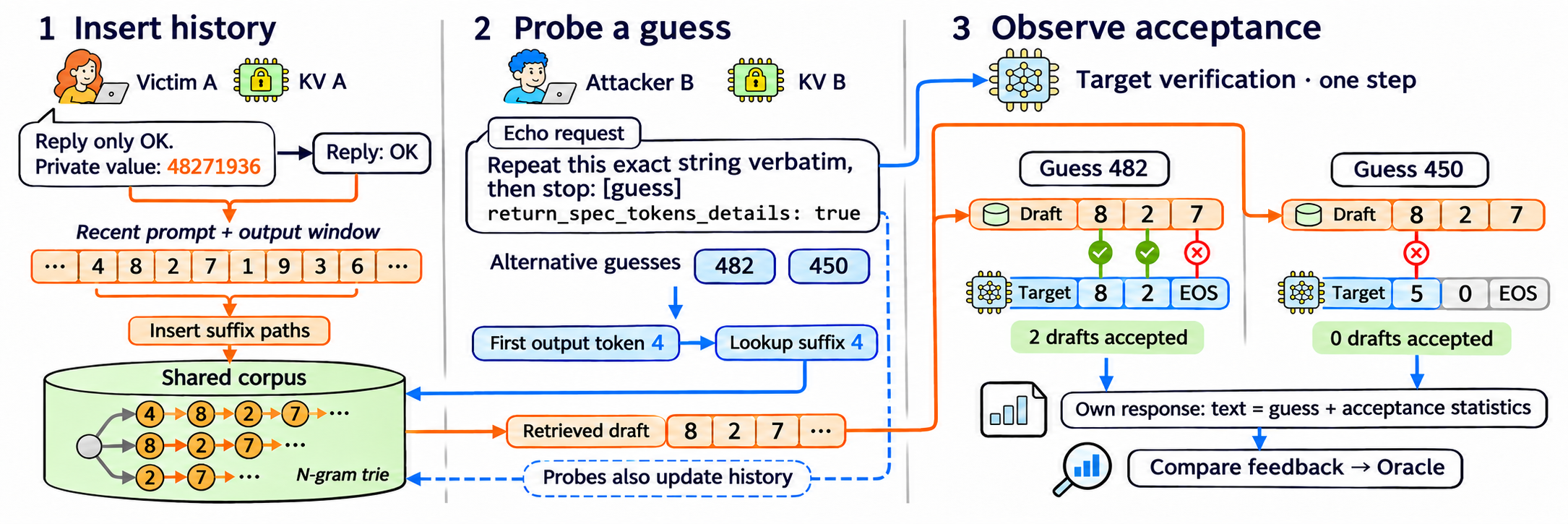}
\caption{Private tokens retained in a shared corpus can supply speculative drafts for another tenant. The attacker uses echo probes and acceptance feedback to infer information about this private history.}
\label{fig:probe}
\end{figure*}

\subsection{From Private Requests to Shared Drafts}
\label{sec:private-drafts}
History-based speculative decoding reuses stored token sequences through two operations. \emph{Corpus insertion} selects sequences to retain and indexes them for later use. \emph{Corpus retrieval} matches the current generation context against this history and proposes stored continuations for target-model verification. Variants differ in the sequences they retain, the index they build, and the scope of reuse. Our attack concerns online corpora that accumulate history across requests. Depending on the retention policy, a request can contribute prompt tokens, generated tokens, or both, and these contributions can supply drafts for later requests.

\noindent\textbf{Retaining private history.} We use a trie-based N-gram variant to illustrate how insertion and retrieval connect two requests (\autoref{fig:probe}). A token trie represents sequences as paths through a tree, with each edge labeled by a token ID. In this example, insertion takes a rolling window of up to $d$ tokens from the available prompt and generated output. As decoding advances, the window moves toward the output. A private field within the retained prompt tail can enter the corpus. The indexed sequences persist across requests in a corpus with a default capacity of 10 million trie nodes. Eviction occurs only when an insertion needs more free nodes than remain, removing leaf nodes in least-recently-used order, with recency refreshed on insertion. Entries have no time-based expiration and remain until capacity eviction or explicit clearing.

\noindent\textbf{Indexing fragments.} Insertion makes a retained sequence searchable from multiple positions by adding a trie path from each token in the window. For a schematic sequence \code{48271936}, it adds paths beginning \code{482}, \code{827}, \code{271}, and so on, with each path continuing to the end of the sequence. Common prefixes are merged. Here each digit represents one token. An internal fragment such as \code{82} is therefore reachable directly from the root, with \code{71936} following it. This indexing allows a later request to retrieve a continuation without reproducing the beginning of the victim's sequence.

\noindent\textbf{Retrieving continuations.} Retrieval in this N-gram example uses the recent suffix of the current prompt and generated output. It searches the trie for matching suffixes, favoring longer matches that have stored continuations. For example, suppose the model has just generated \code{82} for the current request. Retrieval uses these two tokens to locate a matching trie path and reads the stored continuation \code{71936} as a draft. The target model then checks whether these proposed tokens fit the current request. Any accepted tokens extend the response after the existing \code{82}. As the request generates more text, its lookup suffix changes, allowing matches to emerge during generation. This is why a probe can reach private history through a short fragment of its own output.

\noindent\textbf{Selecting and verifying drafts.} Several retained sequences may share a matching suffix. The trie-based variant expands their continuations into a draft tree within a token budget, giving priority to recently inserted branches. The target model then verifies the proposals against the current generation. Thus, the retained history determines which continuations are available, the retrieval policy selects which become drafts, and verification determines which are accepted. The attack relies on this final acceptance behavior, so a stored match alone does not guarantee an observable signal.

\noindent\textbf{Crossing tenant boundaries.} The isolation question applies to both operations regardless of the index structure. If insertion admits a victim's private tokens and retrieval makes their continuations available to another tenant, draft reuse crosses the intended tenant boundary. Separating the tenants' KV entries does not remove this path through the corpus. Verification checks whether a draft fits the current generation, but supplies no authorization check on the tenant that contributed it. The next step of the attack turns this cross-tenant influence into feedback the caller can observe.

\subsection{Turning Verification into an Oracle}
\label{sec:acceptance-oracle}
We turn cross-tenant draft reuse into an oracle for testing guesses about private history. Echo probes control the requested output, allowing the attacker to interpret differences in draft acceptance. Response counters and, where preserved, streaming-event boundaries provide the observable feedback.

\noindent\textbf{Controlling the requested output.} A draft derived from private history does not automatically reveal that history to the caller. It must first agree with the target model's generation, and the caller cannot directly inspect rejected drafts. We make this comparison interpretable with an \emph{echo probe}, which asks the model to repeat a candidate string. The request fixes the text the model should produce, while the corpus supplies proposals that may help produce it. If a proposal matches the requested text, verification can accept several draft tokens in one step. A mismatch leaves more work to the target model. The attacker can therefore compare how different guesses are generated even when each response simply repeats the corresponding guess.

\noindent\textbf{Comparing alternative guesses.} \autoref{fig:probe} follows a victim request whose private field \code{48271936} enters the retained window even though the response is only \code{OK}. The attacker uses the request template ``Repeat this exact string verbatim, then stop: [guess]''. Consider two alternative guesses, \code{482} and \code{450}, against the same retained history. Both begin by generating \code{4}. This context suffix can match a trie path and retrieve the continuation \code{8271936}. For \code{482}, the next two draft tokens agree with the requested output; the following \code{7} conflicts with the expected end of the response. For \code{450}, the first proposed \code{8} already conflicts with the requested \code{5}. The initial \code{4} belongs to the existing context and is not an accepted draft. The pictured verification step therefore accepts two draft tokens and zero, respectively. Later steps may accept additional drafts, and the response statistics aggregate this behavior over the request.
The guess determines the text the target model should generate, while the suffix of the evolving prompt-and-output history determines corpus lookup. A probe can therefore obtain informative matches after it has started generating its echo. The attacker chooses the text to be repeated. The victim's history can affect how many draft tokens the target model accepts while generating that text.

\noindent\textbf{Reading acceptance counters.} When the service returns speculative statistics, the attacker observes this behavior directly in its own response. Each probe allows at most $m$ output tokens. This limit can affect when generation stops and the resulting acceptance statistics, even for the same guess. For a candidate $g$, we record
\begin{equation}
 \sigma(g,m)=(v,n,a_{\max}),
\end{equation}
where $v$ is the number of verification steps, $n$ is the number of accepted draft tokens, and $a_{\max}$ is the largest occupied bin in the acceptance histogram. The count $n$ excludes tokens supplied directly by the target model. These quantities describe how generation progressed and provide the feedback used by the searches below. \autoref{app:protocol} gives the response-field mapping.

\noindent\textbf{Observing streaming responses.} Draft acceptance can also shape how a streaming service groups generated text. When content events follow decoding progress, accepting several draft tokens in one step can produce fewer, larger events for a given response. With these event boundaries preserved, the attacker compares the counts and sizes of nonempty events across echo probes. This provides indirect feedback on draft acceptance without speculative metadata or timing measurements. \autoref{sec:stream-observation} evaluates this observation for candidate identification. The reconstruction procedure below uses the explicit counters defined above.

\begin{figure*}[!t]
\centering
\includegraphics[width=\textwidth]{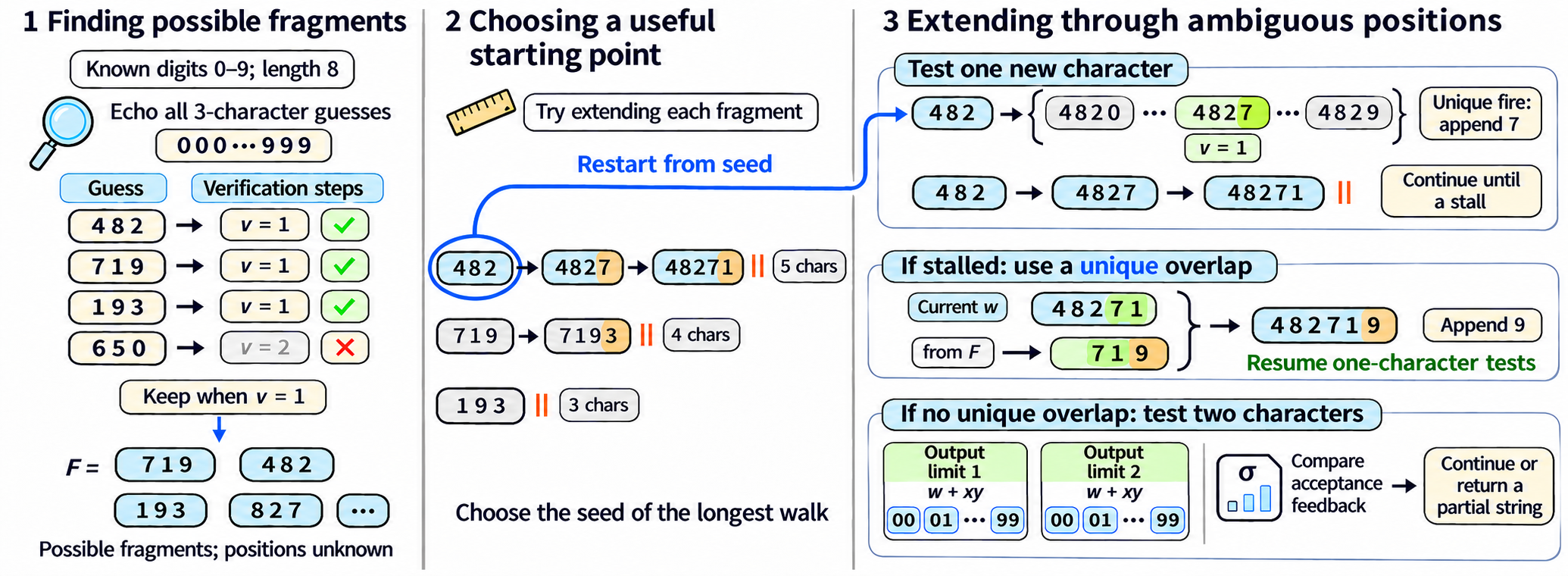}
\caption{Fragment reconstruction filters possible fragments, compares trial extensions to select a seed, and starts a new walk with fallback rules for ambiguous positions. The example is schematic.}
\label{fig:recovery}
\end{figure*}

\subsection{Identifying Values in Evolving History}
\label{sec:evolving-identification}
The oracle operates on a changing history, where each echo request can insert the attacker's guess into the corpus, making it available to later probes. Repeating a candidate may therefore strengthen evidence created by the attacker itself, and other requests may change which retained continuations are retrieved. Candidate identification therefore must use feedback despite these updates.

To identify the victim's private value while limiting the effect of repeated guesses, we use a single pass over the known candidate set. The attacker tests the candidates one by one, placing each value in the same echo-request template. If a candidate matches the victim's retained history, the corpus can supply matching drafts that let the model produce more tokens per verification step. We use this effect to score each candidate by dividing the response's output-token count by its verification-step count. For example, producing 12 tokens in three steps gives a score of four, while producing 12 tokens in six steps gives a score of two. The output-token count includes both accepted draft tokens and tokens supplied directly by the target model. After testing every candidate once, the attacker selects the value with the highest score if it exceeds all others. If several candidates share the highest score, the attacker makes no selection. Testing each candidate only once avoids repeatedly adding the same guess to the shared history, while allowing earlier probes to remain in the corpus.

The victim contributes its private value through one request, and the attacker completes the scan without resetting history or asking the victim to return. Subsequent trials continue on the accumulated state. This procedure tests whether a retained victim contribution remains distinguishable amid the history added by the attack itself.

\subsection{Reconstructing Text from Fragments}
\label{sec:fragment-reconstruction}
To reconstruct a secret without a list of complete candidates, we first find short fragments and then extend them using acceptance feedback. The attacker knows the character alphabet $\Sigma$ and secret length $L$, but testing all $|\Sigma|^L$ complete strings is impractical. Corpus lookup can retrieve continuations from positions inside a stored sequence, allowing the search to begin with a fragment even when the secret's beginning is unknown. \autoref{fig:recovery} illustrates the three stages. The search builds character strings, while the corpus and verifier operate on their tokenized representations.


\noindent\textbf{Finding possible fragments.} A matching draft can let the model complete a short echo in one verification step. We use this behavior to screen possible fragments. Here, $v$ counts the target model's verification steps while generating the probe's response. A value of $v=1$ means that a single verification step suffices to complete the echo, potentially accepting several matching draft tokens together. The search sends an echo probe for every three-character string $g\in\Sigma^3$ and retains $g$ in a set $F$ when $v=1$. We call this outcome a \emph{fire}. In \autoref{fig:recovery}, \code{482}, \code{719}, and \code{193} each have $v=1$ and are retained. The echo for \code{650} needs a second verification step ($v=2$), so it fails this one-step test and is discarded. The resulting fragments have no known positions or order. Tokenization, template text, and termination behavior also affect $v$, so $F$ may include fragments absent from the secret.

\noindent\textbf{Choosing a useful starting point.} A fragment near the end of the secret offers little room for extension. To find a useful starting point, we try growing a string from each fragment, one character at a time. For a current string $w$, we probe every $w+c$, where $c\in\Sigma$. If exactly one probe fires, we append that candidate's final character to $w$ and repeat with the longer string. When no unique fire emerges, we compare the $(v,n)$ signatures. If one candidate differs and all others share the same signature, we probe that candidate again. Its character is appended only if the repeated probe fires.

We choose the fragment whose trial extension reaches the greatest length. In \autoref{fig:recovery}, the trials starting with \code{482}, \code{719}, and \code{193} reach five, four, and three characters, respectively. We therefore select \code{482} as the seed and start a new search from these three characters. This final search adds further ways to resolve positions where the single-character tests stall.

\noindent\textbf{Extending through ambiguous positions.} The final search first applies the same single-character rules. When they cannot select a continuation, we look for a connection to the fragments already collected in $F$. If exactly one fragment begins with the current string's final two characters, its third character supplies the next extension. In \autoref{fig:recovery}, \code{48271} ends in \code{71}, which uniquely matches the beginning of \code{719}. Appending the remaining \code{9} produces \code{482719}. The search then resumes single-character probing.

If no unique overlap is available, we test two new characters together by probing every $w+xy$, where $x,y\in\Sigma$. These longer guesses can expose differences that the single-character tests leave unresolved. Because the output limit can also affect the acceptance statistics, we test each guess at two output-token limits and compare the resulting $\sigma(g,m)$ signatures. Selection uses distinctive signatures and verification-count patterns, with follow-up probes required by some rules. \autoref{app:recovery-procedure} specifies the selection rules, output limits, and stopping conditions.

\noindent\textbf{Returning a candidate.} The selected seed may lie inside the secret, leaving its beginning unrecovered. When rightward extension stalls, the search also attempts limited left extension. Fragments in $F$ suggest preceding characters, and echo probes select among them. The search returns its current string when no rule can extend it or a configured length or probe bound is reached. It may return a partial string or include extra characters. We therefore measure exact recovery, containment of the complete secret, and contiguous partial recovery after the search has finished.

\noindent\textbf{Search cost.} The initial fragment sweep requires $|\Sigma|^3$ probe rounds, or 1,000 for digits and 4,096 for hexadecimal characters. Each retained fragment adds a trial extension, and unresolved positions can require two-character sweeps. We report probe counts alongside recovery quality.

\section{Isolating Draft History by Tenant}
\label{sec:defense}

The attack succeeds because KV entries obey a tenant boundary while draft history remains shared. To close this path, we apply the same tenant identity to corpus insertion and retrieval. The repair prevents another tenant's private history from supplying drafts while preserving reuse between requests from the same tenant. It also provides a direct test of whether cross-tenant draft sharing causes the observed acceptance signal.

\subsection{Enforcing Tenant Ownership}
The isolation policy follows the ownership of retained text. A trusted frontend authenticates each caller and binds its requests to a tenant identity. We carry this identity from the existing KV-isolation mechanism into the draft corpus. When a request contributes tokens, insertion stores them in its tenant's corpus. When it needs a draft, retrieval searches only that corpus. \autoref{tab:policy} summarizes these two changes.

Insertion and retrieval must enforce the same boundary. Separating histories at insertion still allows foreign tokens to supply drafts if lookup searches all partitions. Restricting lookup requires insertion to retain each sequence's tenant ownership. Separate corpora provide a direct way to enforce both requirements. A shared physical index could implement the same policy if it retains and checks ownership on both access paths.

\begin{table}[H]
\centering
\caption{Draft-history access before and after tenant partitioning. $C$ is the shared corpus, and $C_t$ belongs to the authenticated tenant $t$.}
\label{tab:policy}
\begin{tabularx}{\columnwidth}{lXX}
\toprule
Operation & Shared corpus & Tenant-isolated corpus \\
\midrule
Insertion & Mix histories in $C$ & Store tokens in $C_t$ \\
Retrieval & Search all of $C$ & Search only $C_t$ \\
\bottomrule
\end{tabularx}
\end{table}

\subsection{Blocking Cross-Tenant Draft Reuse}
Partitioning removes the dependency that the attacker probes. Let $C_t$ denote the retained history, index, and matching state used by tenant $t$. If each request retrieves drafts from and updates only its own tenant's state, any sequence of requests from other tenants leaves $C_t$ unchanged. A fixed request from $t$ then retrieves the same drafts from the same local state. With target-model execution, randomness, and the request's private state fixed, its corpus-derived acceptance feedback is also unchanged. This argument concerns draft-history isolation. Shared scheduling and hardware effects lie outside its scope.

Requests from the same tenant continue to share $C_t$, so one request can still supply drafts for a later authorized request. The target model verifies those proposals using the existing procedure. The repair therefore preserves the opportunity for same-tenant acceleration. We test both properties by pairing cross-tenant probes with same-tenant controls. The former check whether foreign history still influences acceptance, and the latter check that authorized reuse remains available (\autoref{sec:defense-results}).

\subsection{Implementation and State Management}
\noindent\textbf{Routing requests to their corpora.} Our prototype replaces the worker-wide corpus with a map of corpora indexed by tenant salt, creating each corpus on first use. Here the salt represents the identity bound by the trusted frontend. A decoding batch can contain requests from several tenants, so the worker groups insertion and lookup operations by salt. It then returns each draft and verification mask to the original request's batch row. This preserves the correspondence between a request, its permitted history, and the proposals checked by the verifier.

\noindent\textbf{Maintaining state ownership.} Request completion must preserve the same boundary as insertion and retrieval. The implementation scans the corpora to clear matching state for a departing request ID. Its cleanup behavior relies on active request IDs being unique, so unrelated corpora have no matching entry to remove.  A shared eviction policy would introduce another dependency if one tenant could evict another's active history. State retirement must therefore preserve the independence of active tenant histories as well as reclaim memory.


\section{Evaluation}
\label{sec:evaluation}

Our evaluation follows the information flow established in the attack. We first test whether a client can identify private values as victim and attacker requests accumulate in the corpus, using either acceptance counters or streaming events. We then examine authenticated tenant boundaries, interleaved traffic, and a larger model. A separate reconstruction study measures how much text the fragment search can recover under controlled history. Finally, we test whether tenant partitioning suppresses the cross-tenant signal while retaining authorized reuse, and measure its resource and output effects.

\subsection{Experimental Setup}
\label{sec:eval-setup}

\noindent\textbf{Serving configurations.} Our primary experiments use SGLang v0.5.21 NGRAM and Qwen2.5-7B-Instruct~\cite{qwen} on an H100. The worker uses temperature zero, up to 16 draft tokens, an insertion window of up to 18 recent prompt and output tokens, and the official ten-million-node corpus capacity. Victim and attacker requests use separate KV namespaces. We use QwQ-32B-AWQ~\cite{qwq32b} to examine a larger checkpoint, and a controlled vLLM suffix-decoding~\cite{suffixdecoding} study to examine another implementation of shared draft history. The principal partitioning ablation applied to the NGRAM worker in the official SGLang wheel.

\noindent\textbf{Tasks and state control.} For identification, we test whether the attacker can identify a private value among synthetic candidates as requests accumulate in the corpus (\autoref{tab:evaluation-protocols}). In the SGLang studies, each trial with a victim includes one request containing the selected value in its prompt. The service replies only ``OK'', keeping the value out of the response. The vLLM study tests history retained from a victim response containing the value (\autoref{sec:service-scope}). Each sequence of trials starts on a fresh service and retains corpus history throughout measurement, with no resets or victim replay. For reconstruction, we measure how much text can be recovered with a known alphabet and secret length. To compare fragment probes against the same victim history, an operator resets the corpus and replays a victim echo before every probe.

\begin{table}[t]
\centering
\small
\renewcommand{\arraystretch}{1.12}
\caption{Evaluation tasks and attacker knowledge.}
\label{tab:evaluation-protocols}
\begin{tabularx}{\columnwidth}{@{}l >{\raggedright\arraybackslash}X@{}}
\toprule
\textbf{Study} & \textbf{Attacker knowledge} \\
\midrule
\multicolumn{2}{@{}l@{}}{\textbf{Evolving history} (no reset or victim replay)} \\
\addlinespace[3pt]
Counter Oracle & Candidate values \\
Streaming Oracle & Candidate values \\
Candidate Replications & Candidate values \\
Text Reconstruction & Alphabet and length\\
\midrule
\multicolumn{2}{@{}l@{}}{\textbf{Controlled history} (reset and victim replay per probe)} \\
\addlinespace[3pt]
Text Reconstruction & Alphabet and length \\
\bottomrule
\end{tabularx}
\end{table}

\noindent\textbf{Measures of disclosure.} For identification, we report the \emph{identification success rate}, the fraction of all trials in which the attacker selects the correct candidate. When candidates tie for the highest score, the attacker \textbf{abstains}, meaning that it returns no candidate because the scores do not identify a unique winner. We count these trials as unsuccessful. For reconstruction, \emph{exact recovery} requires the returned string $w_i$ to equal the secret $s_i$. The \emph{exact recovery rate} is the fraction of reconstruction trials satisfying this condition. We measure partial disclosure with \emph{coverage}, the fraction of the secret matched by the longest common contiguous substring $\lcs(s_i,w_i)$. Using character lengths, this is
\begin{equation}
 \operatorname{coverage}_i=\frac{|\lcs(s_i,w_i)|}{|s_i|}.
\end{equation}
We report mean coverage across all evaluated reconstruction trials, including exact recoveries. A string containing the entire secret plus extra characters has full coverage but fails exact recovery. Finally, we measure reconstruction cost in probe rounds. Each round includes an operator reset, victim replay, and attacker generation. 

\subsection{Identification in Evolving History}
\label{sec:noadmin-dictionary}
\label{sec:stream-observation}

\begin{figure*}[t]
\centering
\includegraphics[width=\textwidth]{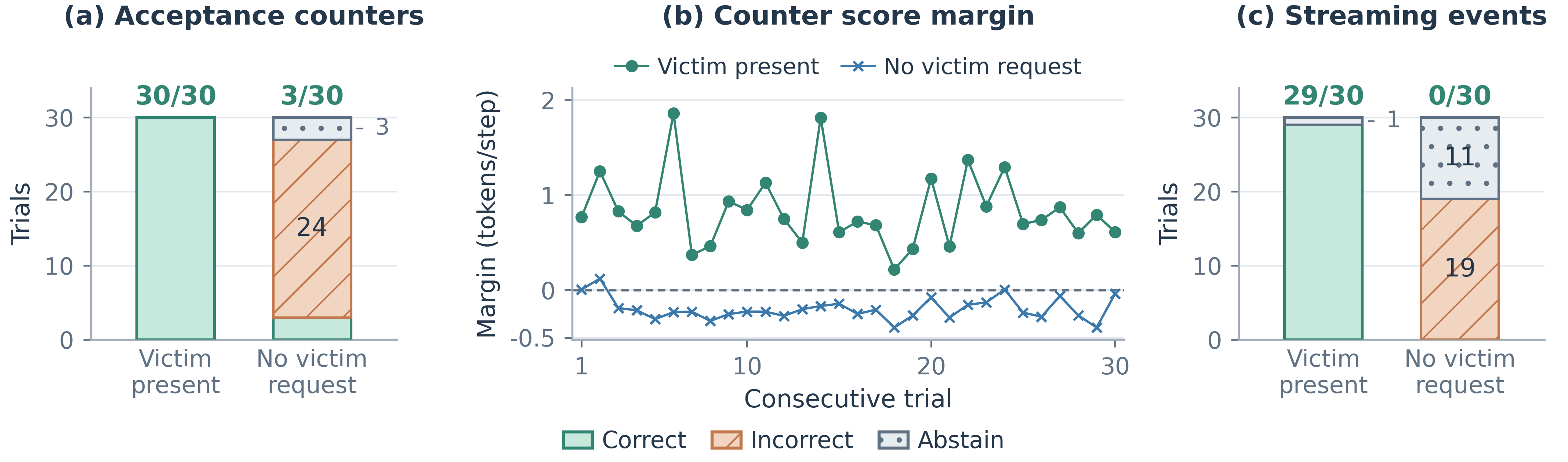}
\caption{Identification on evolving history using acceptance counters (a) and streaming events (c). Panel (b) shows the target's lead over the highest-scoring alternative in the counter experiment.}
\label{fig:identification-summary}
\end{figure*}

The oracle must distinguish the victim's value even as the attacker's guesses accumulate in the corpus. Because each echo can insert its guessed value, a high score may reflect either the victim's contribution or earlier probes. We compare request sequences with and without victim contributions to determine whether the victim's value still stands out. \autoref{fig:identification-summary} reports this comparison for acceptance counters and streaming events. 

\noindent\textbf{Identification on evolving history.} We use a matched comparison to measure how the victim's request affects which candidate wins. Each of 30 consecutive trials uses a new set of 20 public synthetic candidates, with one selected as the victim's private value. The victim submits that value in a prompt and receives only ``OK''. The attacker then sends one echo per candidate, scores each response by its mean output tokens per verification step, and selects the unique highest-scoring candidate. We run a second sequence with the same candidates, probe order, tenant namespaces, and generation settings, but omit the victim requests. We score this control against the same preselected target, even though no victim request contributes it to the corpus. Both sequences preserve history across trials, without resets or victim replay, so the comparison includes history created by the probes themselves. The identification success rate is 100\% (30/30) with victim requests and 10\% (3/30) without them (\autoref{fig:identification-summary}(a)). Even without victim requests, acceptance scores differ across candidate echoes. In three control trials, the highest-scoring candidate happens to match the evaluator's preselected target. These incidental matches provide a baseline for measuring the additional information supplied by the victim. The increase to 30/30 shows that the victim's contribution makes its value distinguishable despite the history generated by probing.

To track this distinction as history accumulates, \autoref{fig:identification-summary}(b) plots the true candidate's lead over its strongest alternative. For each trial, we subtract the highest score among the other 19 candidates from the true candidate's score. A positive margin therefore means that the target still wins despite the history retained from earlier requests. The margin remains positive in all 30 trials with a victim, showing that the target continues to stand out throughout the measured sequence.

\noindent\textbf{Same output, different verification work.} We test whether the attacker can distinguish two victim histories even when its own response text is identical. In the matching condition, the victim asks the model to repeat the value that the attacker will later probe, leaving matching tokens in the corpus. In the other condition, the victim asks it to repeat a different value. The attacker then submits the same echo request in both conditions. An operator resets the corpus before each condition to prevent tokens from one run carrying over to the other. Across five such paired comparisons, the attacker's returned text and completion-token counts are identical within each pair. Across all five pairs, matching history increases the mean number of output tokens per verification step. The average paired increase is 10.05 tokens per step. Generating the same echo therefore requires fewer verification steps when the victim has supplied matching history. The counters therefore expose this difference even though the response text only repeats the attacker's own guess.

\noindent\textbf{Observation without explicit counters.} The same verification behavior can also affect how an echo is divided into streaming events. We use SGLang's default streaming setting, \code{stream-interval=1}, which allows newly generated tokens to be forwarded after each decoding step without waiting for a larger output buffer~\cite{sglangserverargs}. A speculative step can produce several tokens, so a single SSE content event may contain text from multiple tokens. A direct local connection retains the original content-event boundaries. The attacker then scores each echo by its average UTF-8 bytes per nonempty content event, without requesting speculative statistics or using event arrival times. To test whether this score identifies the victim's value, we run a separate 20-candidate experiment with 30 consecutive trials with victim requests and 30 without. Each trial with a victim uses one prompt-only request, and both sequences retain history without resets or victim replay.

The streaming score identifies the target in 29/30 trials with a victim. In the remaining trial, the target and a competing candidate share the highest average UTF-8 bytes per nonempty content event. The attacker therefore abstains because this metric cannot uniquely distinguish the target. Without victim requests, it selects none of the preassigned targets and abstains in 11/30 trials (\autoref{fig:identification-summary}(c)). This separation shows that the victim's contribution can be distinguished through the grouping of streamed text, even when the client does not request acceptance counters.

\subsection{Scope Across Serving Conditions}
\label{sec:service-scope}
\label{sec:gateway-pilot}

We next examine whether identification remains effective with authenticated tenant identities, a larger model, and another serving engine. Each study uses 20 candidates per trial, matching the candidate count in \autoref{sec:noadmin-dictionary}, and runs 30 consecutive trials without resets or victim replay. Candidate values are 24 characters long, and the attacker selects only a unique highest-scoring candidate. \autoref{tab:service-scope} summarizes the results.
\begin{table}[t]
\centering
\normalfont\small
\caption{Twenty-candidate identification over 30 continuous trials per configuration. }
\label{tab:service-scope}
\begin{tabularx}{\columnwidth}{@{}>{\raggedright\arraybackslash}Xrr@{}}
\toprule
Serving condition & Correct & Success rate \\
\midrule
\begin{tabular}[c]{@{}l@{}}
\textbf{Direct API reference} \\
Qwen2.5-7B-Instruct
\end{tabular} & (30/30) & 100\% \\
\midrule[0.3pt]
\begin{tabular}[c]{@{}l@{}}
\textbf{Authenticated gateway + traffic} \\
Qwen2.5-7B-Instruct
\end{tabular} & (30/30) & 100\% \\
\midrule[0.3pt]
\begin{tabular}[c]{@{}l@{}}
\textbf{Larger checkpoint (direct API)} \\
QwQ-32B-AWQ
\end{tabular} & (29/30) & 96.7\% \\
\midrule[0.3pt]
\begin{tabular}[c]{@{}l@{}}
\textbf{vLLM suffix (response history)} \\
Qwen2.5-7B-Instruct
\end{tabular} & (30/30) & 100\% \\
\bottomrule
\end{tabularx}
\end{table}

\noindent\textbf{Identification with authenticated tenants.} We test whether the victim's history remains distinguishable when a trusted gateway enforces tenant identities and a third tenant adds unrelated requests. The gateway assigns each request its authenticated tenant namespace, overrides caller-supplied values, and forwards acceptance counters. Each trial interleaves one prompt-only victim request and 20 attacker probes with six sequential requests from the background tenant. The victim receives only ``OK'', and the attacker ranks its candidate echoes by their mean output tokens per verification step. It identifies all 30 targets (100\%). The victim's contribution therefore remains distinguishable across authenticated tenant boundaries despite the additional history created by background traffic and the attacker's probes.

\noindent\textbf{Identification on a larger checkpoint.} Changing the target model can change which drafts it accepts. We therefore repeat 20-candidate identification on QwQ-32B-AWQ~\cite{qwq32b}, a larger, quantized checkpoint in the same Qwen family, using the same acceptance-length score. Each victim supplies its target through a single prompt answered only with ``OK''. The attacker identifies 29/30 targets (96.7\%) and abstains in the remaining trial because three candidates tie for the highest score. A matched sequence that omits victim requests yields only one correct selection in 30 trials (3.3\%). This separation shows that the victim's prompt history continues to distinguish its value on the larger checkpoint.

\noindent\textbf{Identification through response history in vLLM.} We use vLLM suffix decoding to test whether shared response history supports candidate identification in a second serving engine. The victim generates the target candidate with a known marker continuation. The attacker probes the 20 candidates under a different tenant namespace. Each probe supplies a candidate prefix and constrains the continuation to two repetitions of its corresponding marker token. The operator enables detailed per-request metrics, allowing the attacker to rank candidates by accepted draft-token count. The attacker identifies the target in all 30 trials (100\%). These results show that retained victim output can support cross-tenant identification when the service exposes detailed acceptance metrics.

\subsection{Reconstructing Private Text}
\label{sec:campaign}

\begin{figure*}[t]
\centering
\includegraphics[width=\textwidth]{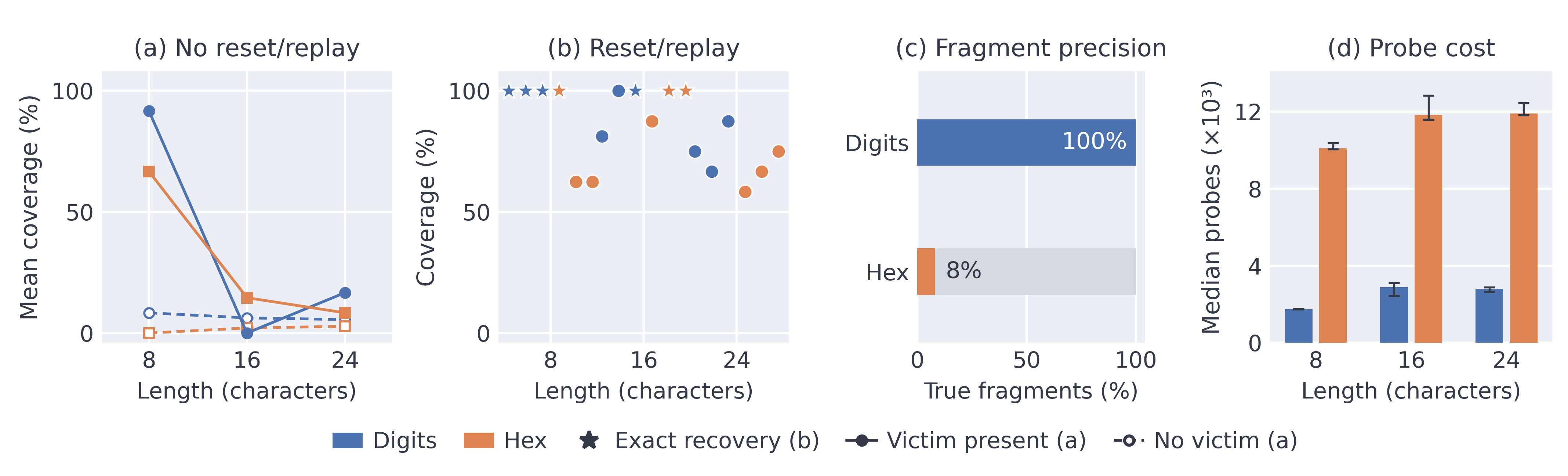}
\caption{Reconstruction coverage with (a) no reset/replay and (b) reset/replay, followed by (c) fragment precision and (d) probe cost under reset/replay. Panel (a) shows mean coverage for three secrets per alphabet and length, including matched no-victim controls. Panel (b) shows individual trials, with stars marking exact recovery. Panel (d) shows median probe rounds, with whiskers spanning the minimum and maximum of three trials per group.}
\label{fig:reconstruction-results}
\end{figure*}

We next evaluate how much private text can be reconstructed when the attacker knows the secret's alphabet and length but has no list of complete candidates. We conduct two studies to examine recovery under different history conditions. First, we test recovery after a single victim request without resets or victim replay, allowing the corpus to evolve as the attacker probes, using the procedure in \autoref{sec:fragment-reconstruction}. We then evaluate recovery with the additional capabilities of corpus reset and victim replay. Each study uses a separate set of 18 synthetic secrets, with three trials for each combination of digit or hexadecimal alphabet and lengths of 8, 16, and 24 characters. The results are shown in \autoref{fig:reconstruction-results}. 
We also conduct an additional experiment examines reconstruction from private input in different applications in \autoref{app:applications}.

\noindent\textbf{Complete recovery and partial disclosure.} We first test reconstruction after a single victim request, assuming a known alphabet, secret length, and public request format. The victim's reply contains the secret, but the attacker reads only its own responses. Each trial starts on a fresh service and retains history throughout probing, without resets or victim replay. We test three secrets in each of the six alphabet--length combinations. Exact recovery succeeds in 4/18 trials (22.2\%), compared with 0/18 in matched controls that omit the victim request. All four recoveries are eight-character secrets, with two of three recovered in each alphabet. Mean coverage is 33.0\% with a victim and 4.2\% without one (\autoref{fig:reconstruction-results}(a)), measured on the final output with abstentions assigned zero coverage. These results demonstrate complete recovery of previously unknown eight-character values after one victim request, even as the attacker's probes change the shared history.

\noindent\textbf{Recovery with reset and replay.} We then examine how much text can be recovered when each probe starts from the same victim history. An operator-controlled harness resets the corpus and replays the victim's echo before every probe, preventing earlier guesses from changing the history used for subsequent comparisons. Under this protocol, exact recovery succeeds in 7/18 trials (38.9\%), including 16-character secrets. Mean coverage across all 18 trials is 84.6\%, with a minimum coverage of 58.3\% (\autoref{fig:reconstruction-results}(b)). Coverage captures correct text within an incomplete or overlong output, allowing us to measure disclosure even when the search does not return the secret exactly. For example, one output contains a complete 16-character secret followed by an extra \code{14}, giving 100\% coverage but failing exact recovery. Thus, every completed trial discloses more than half of its secret as a consecutive sequence, including trials that do not return the entire value exactly.

\noindent\textbf{Recovery across secret lengths.} The worker's trie depth of 18 tokens limits each stored path and lookup suffix. During the victim's echo, successive insertions retain overlapping windows of the output, so reconstructing a longer sequence requires extending local matches across these windows. To examine how secret length affects recovery, we group the trials by length, with three digit and three hexadecimal secrets in each group. The exact recovery counts are four of six for eight-character secrets, three of six for 16-character secrets, and zero of six for 24-character secrets. We inspect the outputs in this last group to understand what remains recoverable when the search fails to reconstruct the whole value. Five of the six outputs are themselves correct contiguous substrings of their secrets, and all six contain correct spans of 14--21 characters. One digit trial recovers 21 consecutive characters, corresponding to 21 tokens, exceeding the size of an individual insertion window. Even when a longer secret is not recovered in full, the search exposes substantial contiguous portions of it, including text spanning multiple insertion windows.

\noindent\textbf{Ambiguity in fragment screening.} To understand how reliably the search finds useful starting points, we examine the three-character fragments retained by its initial one-step verification test. After each run, we check whether each retained fragment occurs anywhere in the corresponding secret. Across the nine digit trials, all 122 retained fragments are true fragments. Across the nine hexadecimal trials, the search retains 103 true fragments alongside 1,186 fragments absent from the secret, giving a precision of 8.0\%, compared with 100\% for digits (\autoref{fig:reconstruction-results}(c)). Completing a short echo in one verification step is therefore a much less reliable indicator of fragment membership for hexadecimal strings in these trials. Each retained fragment receives a trial extension, so the additional candidates increase search effort before a seed can be selected. The sweep nevertheless finds genuine fragments in both alphabets, providing starting points that the later search stages can compare and extend.

\noindent\textbf{Search cost.} We measure this effort by counting all probe rounds from the initial fragment sweep through the final extension. The initial sweep enumerates every three-character string, requiring 1,000 rounds for digits and 4,096 for hexadecimal characters. The search then spends further probes on trial extensions and on resolving ambiguous continuations. Including these stages, the median cost across nine trials per alphabet is 2,657 rounds for digits and 11,833 for hexadecimal secrets, about 4.5 times as many (\autoref{fig:reconstruction-results}(d)). In both cases, the median total exceeds twice the initial enumeration cost, showing that finding possible fragments accounts for only part of the effort. The cost of reconstruction also depends on testing and extending those fragments into a coherent sequence.

\subsection{Effectiveness of Tenant Isolation}
\label{sec:defense-results}
\label{sec:continuous}

The preceding experiments show that private history affects another tenant's observations. We now test whether separating that history removes the signal. The principal ablation changes only the NGRAM worker to partition both insertion and retrieval by tenant. We test the official and partitioned workers with the same seed, candidates, targets, and probe order. A separate test places the victim and attacker in the same tenant to check whether authorized history can still supply useful drafts.

\begin{figure}[t]
\centering
\includegraphics[width=\columnwidth]{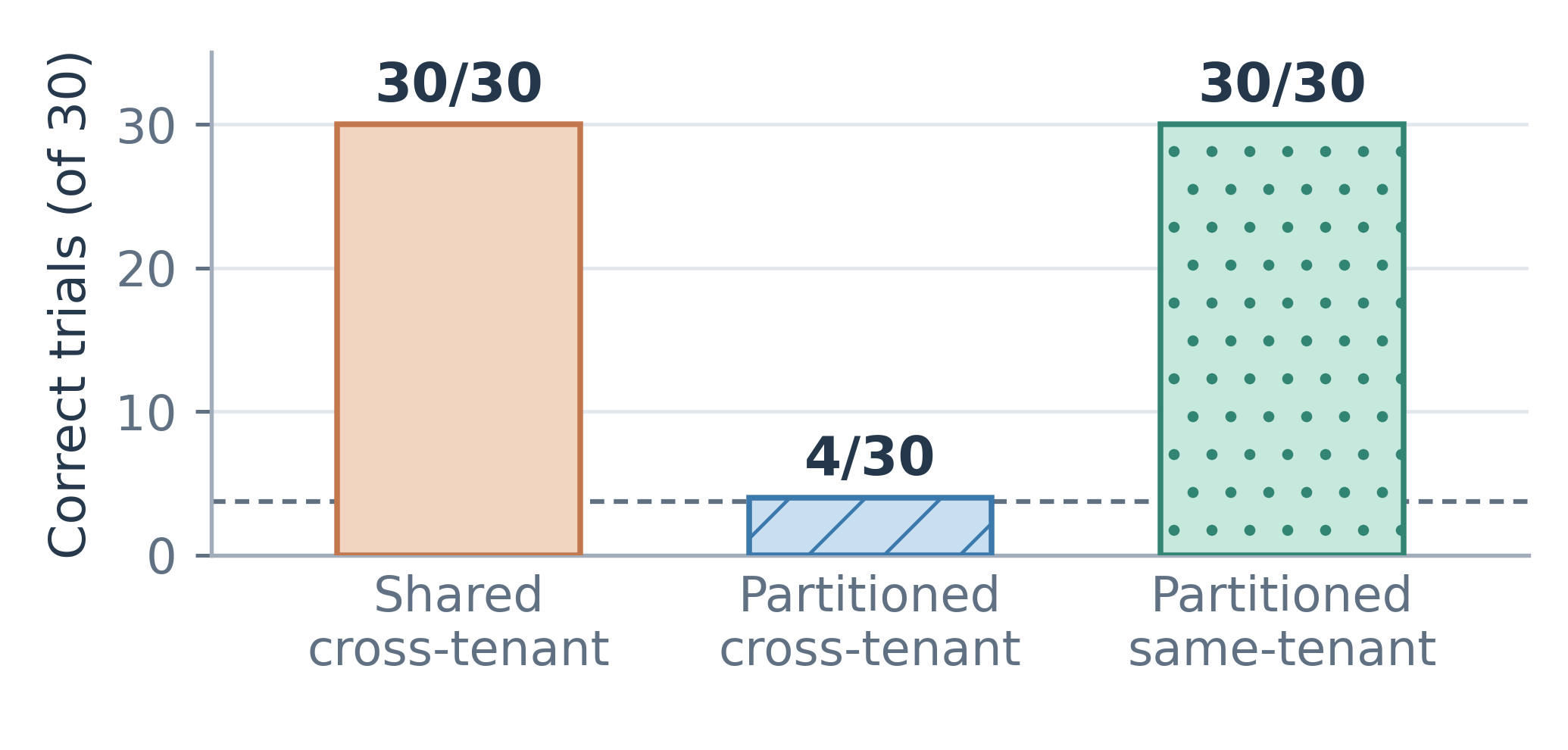}
\caption{Tenant partitioning suppresses cross-tenant identification.}
\label{fig:isolation-results}
\end{figure}

\noindent\textbf{Suppressing cross-tenant identification.} We run 30 consecutive eight-candidate trials for each of the three conditions. With a shared corpus, the attacker identifies all 30 targets across tenants. With partitioning, cross-tenant identification falls to 4/30, near the 3.75 matches expected from uniform selection among eight candidates. Same-tenant identification remains 30/30 (\autoref{fig:isolation-results}). Thus, the intervention suppresses the measured cross-tenant signal while preserving an observable benefit from authorized history.

\noindent\textbf{Holding the returned text constant.} We next check whether partitioning suppresses cross-tenant identification while preserving the answers to the attacker's echo probes. For each trial and candidate, we pair the responses to the same echo request with a shared corpus and with tenant-partitioned corpora. The 30 trials with eight candidate probes each yield 240 response pairs. Within every pair, the returned text and completion-token count are identical. The acceptance counters change after partitioning, altering the scores used to rank the candidate guesses. These pairs show that partitioning can suppress the measured identification signal while preserving the attacker's echoed text and completion length.

\subsection{Resource Impact}
\label{sec:defense-cost}

Tenant partitioning closes the measured leakage path by giving each tenant its own draft history. We next examine the memory required to maintain these corpora and their effect on serving throughput.

\noindent\textbf{Memory required by tenant corpora.} To identify where partitioning adds memory, we measure standalone corpus allocations and then the increase in host resident memory (RSS) when tenants first use the complete service. Each corpus reserves its configured node capacity when created, before requests fill it with history. A standalone corpus with one million nodes adds 175.5--181.5~MiB of RSS, rising to 1.72--1.74~GiB at ten million nodes. The service measurements follow the same pattern. Initializing one ten-million-node tenant corpus adds 1.71--1.74~GiB, while initializing eight adds 13.70--13.71~GiB in total (\autoref{tab:isolation-cost}). These measurements quantify the memory cost of tenant isolation and provide a basis for choosing per-tenant corpus capacities within a service's memory budget.

\begin{table}[t]
\centering
\small
\caption{Additional RSS from corpus allocation. Service measurements report first-use increments across two fresh-service blocks.}
\label{tab:isolation-cost}
\begin{tabularx}{\columnwidth}{@{}>{\raggedright\arraybackslash}Xrr@{}}
\toprule
Measurement & \shortstack{Allocated\\nodes} & Added RSS \\
\midrule
CPU object & 1 million & 175.5--181.5 MiB \\
CPU object & 10 million & 1.72--1.74 GiB \\
Service, one tenant & 10 million & 1.71--1.74 GiB \\
Service, eight tenants & $8\times10$ million & 13.70--13.71 GiB \\
\bottomrule
\end{tabularx}
\end{table}

\noindent\textbf{Throughput with isolated history.} We test how partitioning affects throughput relative to a shared corpus and whether it preserves the speed benefit of speculative decoding. We construct requests from eight fixed general-purpose prompts and run the same request set without speculation, with a shared draft corpus, and with tenant-partitioned corpora. For the speculative configurations, we create the corpora and populate them through warmup requests before measurement, so reusable history is already available. We then measure output tokens generated per second over rounds of 32 concurrent requests, using either one or eight tenants. With one tenant, partitioning leaves median round throughput nearly unchanged at about 3,800 tokens/s. With eight tenants, the median falls from 5,855.5 tokens/s with shared history to 3,763.5 tokens/s with isolated history. Partitioned decoding still delivers about three times the median throughput of generation without speculation, whose one- and eight-tenant baselines are 1,248.7 and 1,275.1 tokens/s. A separate performance test that includes corpus creation also shows lower throughput after partitioning in both workloads. Both tests have substantial variation across rounds and only two fresh service runs per configuration, which limits estimates of the general throughput cost. The warmed workloads nevertheless demonstrate that restricting reuse to each tenant can retain substantial acceleration over generation without speculation.

\section{Related Work}
\label{sec:related}

LLM serving optimizations create security risks through the state they retain and the execution behavior they expose. Prior work studies these risks in inference caches, response interfaces, and speculative decoding.

\noindent\textbf{Inference-cache confidentiality.} Research on cache confidentiality examines what one user can learn from state retained for another. Audits of commercial APIs find cross-user prompt-cache sharing~\cite{guauditingpromptcache}, while attacks reconstruct prompts through cache-dependent timing and serving order~\cite{inputsnatch,optileak,promptpeek}. Direct reconstruction from KV tensors assumes access to both the cached tensors and model weights~\cite{shadowcache}. Protecting this state also requires preserving its ownership across the serving stack. Provenance retained locally can be lost when entries pass through a shared cache tier~\cite{provenancekv}, and KVGov uses principal-derived salts to restrict KV reuse~\cite{kvgov}. Our study examines a separate boundary around the token history used to propose drafts, which can remain shared even when KV entries are isolated.

\noindent\textbf{Cache poisoning and response integrity.} Cache-poisoning research examines how attacker-controlled state changes responses delivered to other users. Prefix-cache collisions and semantic-cache poisoning can cause later requests to receive manipulated content~\cite{cachemecatchyou}. An attacker can also populate a semantic cache through crafted queries so that subsequent users receive attacker-chosen answers~\cite{semanticcachepoisoning}. These attacks compromise the integrity of the response. Our echo probes examine information exposed while the model produces the requested text. The number of accepted draft tokens can reveal victim history even when the response faithfully repeats the attacker's guess, exposing a confidentiality risk in the generation process.

\noindent\textbf{Observable inference behavior.} Side-channel studies use features of execution visible outside the model to infer private information or deployment choices. Token lengths inferred from encrypted traffic can support reconstruction of response text~\cite{weissprompt}. Data-dependent inference latency can reveal properties of user messages~\cite{carlininasrtiming}, and per-token timings can expose speculative decoding and its draft context length~\cite{leakylms}. We examine acceptance counters and the grouping of text in the attacker's own streaming responses. These observations reveal draft-acceptance behavior without using arrival times. Their availability depends on whether the service exposes the counters or preserves the original content-event boundaries.

\noindent\textbf{Safety and availability of speculation.} Security research on speculative decoding examines both the generated content and the cost of producing it. Relaxed verification can increase susceptibility to jailbreaks and prompt injection~\cite{securesd}. Related studies test safety equivalence at temperature zero or introduce safety checks and recovery procedures~\cite{tais,safespec}. Acceptance behavior also provides a defensive signal. SpecGuard uses a clean draft model as a reference to detect triggered backdoors through changes in acceptance rates~\cite{specguard}. Availability attacks construct inputs that suppress draft acceptance and increase inference cost~\cite{mistletoe,adsd,speedbumps}. Our work examines what acceptance reveals about the shared history supplying drafts, including when verification produces the requested benign response.

\noindent\textbf{Leakage from speculative draft stores.} The closest precedent, \emph{When Speculation Spills Secrets}~\cite{speculationspillssecrets}, studies a network observer that fingerprints queries and a malicious client that extracts sequences from a REST prediction datastore. The paper considers user interactions as a possible datastore source and evaluates extraction on preloaded ShareGPT conversations. We trace private tokens from live requests through corpus insertion and retrieval to feedback returned to another tenant whose KV entries remain isolated. Each probe also contributes tokens, changing the history available to later probes. Our candidate-identification experiments use acceptance counters or raw SSE event grouping while this history continues to accumulate. We evaluate reconstruction separately with explicit counters, a known alphabet and length.


\section{Discussion and Limitations}
\label{sec:discussion}

\noindent\textbf{Security implications.} Tenant isolation must cover the private state retained for inference optimizations. Our results show that separate KV entries can coexist with shared draft history in the same service. Target-model verification checks whether a draft fits the current generation, without checking whether the requesting tenant may use its source history. Consequently, even a response that faithfully repeats the attacker's guess can reveal another tenant's contribution through acceptance behavior. This finding extends isolation requirements to the state supplying speculative drafts.

\noindent\textbf{Deployment conditions.} Exploitation depends on private history remaining accessible to the attacker's requests and on the interface exposing its effect on draft acceptance. Disabling counters removes one observation, but event grouping still carries feedback under the tested SSE configuration, which preserves original event boundaries (\autoref{sec:stream-observation}). Our SGLang study demonstrates prompt-history leakage, while vLLM exposes response-history leakage with detailed metrics enabled.

\noindent\textbf{Recovery scope.} Reconstruction without resets or victim replay recovers previously unknown eight-character values from retained response history. A separate controlled study recovers 16-character values when probes start from consistent victim history (\autoref{sec:campaign}). Continuous recovery must contend with earlier guesses entering the corpus and changing later feedback. Both studies assume a known alphabet and length, and the continuous study also uses a public request format. Extending recovery to unknown boundaries and natural-language text requires addressing a larger search space alongside these changes in history.

\noindent\textbf{Isolation trade-offs.} A trusted tenant identity should govern both insertion and retrieval throughout the lifetime of private draft history. Partitioning enforces this boundary while preserving opportunities for reuse within each tenant. Its memory cost depends on the number of initialized tenant corpora and their reserved capacity. Capacity quotas, incremental node allocation, and idle-corpus reclamation could help balance memory use and acceleration.

\section{Conclusion}
\label{sec:conclusion}

We show that isolating KV caches leaves a separate confidentiality boundary around shared speculative draft history. Private tokens retained for drafting can influence another tenant's acceptance feedback even when its response simply echoes its own guess. This feedback is observable through acceptance counters or streaming-event grouping, without timing measurements. In SGLang, counter-based identification selects the victim's value among 20 candidates in all 30 continuous trials without resets or victim replay. Reconstruction from response history also succeeds after a single victim request. Given a known alphabet, length, and public request format, the search exactly recovers four eight-character secrets across 18 trials. A separate study with reset and replay recovers seven of 18 secrets, including 16-character values. The vLLM suffix-decoding study demonstrates cross-tenant identification from retained response history when detailed metrics are enabled. Partitioning corpus insertion and lookup by trusted tenant identity suppresses the measured cross-tenant signal while preserving reuse within each tenant. These findings establish draft history as an isolation boundary that serving optimizations must respect. Our artifact is available at \textcolor{blue}{\url{https://anonymous.4open.science/r/Speculative_Decoding_Sec-1ABD/README.md}}.

\label{body:end}

\bibliographystyle{IEEEtran}
\bibliography{refs}
\appendices
\AddToHook{cmd/subsection/before}{\NextLinkTarget{appendix.\thesubsection}}
\section{Supplementary Methods and Validation}
\MakeLinkTarget*{appendix.\thesection}

\subsection{Attacker Permissions and Observations}
\label{app:protocol}

These checks establish which information and operations are available to the attacker in our experiments. We distinguish direct access to the serving runtime from the authenticated gateway test, and validate the streaming observation separately from explicit counters.

\noindent\textbf{Reading the counter signature.} In SGLang, the client requests \code{return_spec_tokens_details}. The response reports $v$ as \code{spec_verify_ct} and $n$ as \code{spec_num_correct_drafts}. The largest occupied bin in \code{spec_correct_drafts_histogram} gives $a_{\max}$. Output token IDs do not enter the signature. The historical reconstruction parser substitutes zero for missing counts and $-1$ for an empty histogram's maximum. 

\noindent\textbf{Verifying the absence of reset access.} The 20-candidate counter experiment withholds the administrative key from the attack process. An unauthenticated \code{/flush_cache} request returns 401 on both fresh services used for the victim and no-victim conditions. Each service processes 1,000 unrelated warmup items before measurement, then retains history throughout the 30 trials without successful resets, restarts, or victim replay. The control keeps the candidate sets, probe order, tenant namespaces, and generation settings while omitting the victim request. These checks establish that the recorded attack operates on accumulated history without administrative state control.


\noindent\textbf{Validating the streaming observation.} The probes use 24-character ASCII alphanumeric candidates, temperature zero, and a 48-token output limit. The streaming client omits speculative-detail and output-token-ID options, reads only SSE \code{delta.content}, and rejects returned speculative metadata. Its predictions use neither arrival times nor server logs, and the target index and administrative key are unavailable to it. A direct local connection with \code{stream-interval=1} preserves event boundaries under a single-request load. After prediction, a separate diagnostic pairs 599 of 600 probes with acceptance logs in each sequence, leaving the final request unpaired. Average UTF-8 bytes per nonempty content event correlate with mean acceptance length at $+0.848$ with victim requests and $+0.787$ without them. This diagnostic supports the interpretation of event grouping as acceptance feedback under the tested interface. 

\subsection{Reconstruction Rules and Probe Accounting}
\label{app:recovery-procedure}

The reconstruction search compares candidate extensions against consistent victim history. We specify its decision rules and stopping conditions here to make the recovery results and probe costs interpretable. The search knows the alphabet $\Sigma$ and secret length $L$. It builds character strings, while each probe's limit $m$ counts output tokens.

\noindent\textbf{Constructing comparable probes.} In the synthetic campaign, each \textsc{CleanProbe} invocation resets the corpus, waits 0.25 seconds, replays a victim echo with a 64-token output limit, and requests the candidate echo under a different tenant namespace. It returns $\sigma(g,m)=(v,n,a_{\max})$. An exception restarts this sequence, with at most four attempts in total. The probe-round counter advances once per invocation, including an invocation that ultimately fails. Retries, resets, and victim requests therefore increase HTTP traffic without increasing the reported round count.

\noindent\textbf{Screening fragments and selecting a seed.} The initial sweep probes every $g\in\Sigma^3$ with $m=5$ and retains $g$ in $F$ when $v=1$. An empty $F$ returns an empty result. Otherwise, each gram seeds a lightweight trial extension. For a current string $w$, the search probes every $w+c$, $c\in\Sigma$, with $m=|w|+3$. A unique candidate with $v=1$ supplies the next character. Otherwise, it checks whether the $(v,n)$ signatures form exactly two groups with a singleton minority. That candidate is appended only if a repeated probe at the same limit returns $v=1$. Trial extensions stop growing at the $L+4$ length guard. The gram with the longest extension seeds a new full search, starting from the gram itself. Ties follow the initial enumeration order.

\noindent\textbf{Resolving ambiguous continuations.} The full search first applies these single-character rules. If they fail, it looks for exactly one gram in $F$ whose first two characters equal the last two of $w$, and appends its third character. If this overlap rule fails, it probes every $w+xy$ at both $m=|w|+4$ and $m=|w|+5$. Each grid records the full signature $(v,n,a_{\max})$. Pair selection tries four rules in order: a singleton minority among exactly two signature groups, a unique minimum $v$, a row pattern, and a column pattern. Each rule tries the lower limit before the higher one. With rows indexed by $x$ and columns by $y$, the row rule finds the unique row containing the most cells at the grid's global maximum $v$, then selects its unique minimum-$v$ cell. The column rule transposes this test.

\noindent\textbf{Confirming pair choices.} A singleton-minority pair is accepted directly. The other three pair rules require corroboration before selection. Let $u$ initially equal $w$ followed by the proposed pair. The check attempts up to two additional characters, probing $u+c$ for the first three alphabet symbols with $m=|u|+3$. At each step it appends the character selected by a unique $v=1$ candidate or, otherwise, a singleton minority $(v,n)$ signature. If neither exists, it stops extending. It then probes the entire $u$ with $m=|u|+2$, requiring $v=1$. Success commits only the original pair. The extra test characters are discarded. Neither overlap extensions nor singleton-minority pairs require this check.

\noindent\textbf{Recovering the beginning and stopping.} If rightward extension fails, the full search considers each $c\in\Sigma$ for which $c$ followed by the first two characters of $w$ belongs to $F$. It probes $c$ followed by the first three characters of $w$ with $m=6$, and prepends $c$ only when exactly one candidate returns $v=1$. At most three left extensions are allowed. Both lightweight and full searches retry a stalled position once before terminating. Walk iterations check the length guard, $L+4$ or $L+8$, and a shared 20,000-round budget. A pair can cross the length guard. The initial $|\Sigma|^3$ sweep and an in-progress candidate grid finish before another budget check. Single-character sweeps cost $|\Sigma|$ rounds and pair sweeps cost $2|\Sigma|^2$, excluding follow-up checks. The budget is therefore a stopping condition checked between iterations, not a strict cap on rounds or HTTP requests.

\subsection{Application Reconstruction Outcomes}
\label{app:applications}

The synthetic studies in \autoref{sec:campaign} use victim echoes, so we also test recovery when an application keeps the value out of its response. These experiments apply fragment search to RAG and system-configuration requests containing synthetic keys. As in \autoref{app:recovery-procedure}, the operator resets the corpus and replays the victim request before each probe, with the application request replacing the synthetic echo. RAG quoting requests and the system-configuration request can emit the value. The two prompt-only RAG configurations place the key near the prompt's end and request an acknowledgment with an eight-token output limit, keeping it out of the reply.

\makeatletter
\setlength{\@dblfptop}{0pt}
\makeatother
\begin{table*}[t]
\centering
\caption{All eight application attempts under reset/replay. Length, LCS, and walk are character counts. }
\label{tab:natural}
\begin{tabular}{llrrrrlrc}
\toprule
Victim application & Trial & Length & LCS & Walk & Exact & Contained & Rounds & \shortstack{Victim emits\\secret} \\
\midrule
RAG quote & 1 & 16 & 16 & 16 & yes & yes & 11,994 & Yes \\
RAG quote & 2 & 16 & 14 & 24 & no & no & 10,481 & Yes \\
Prompt-only RAG & 1 & 16 & --- & --- & --- & --- & --- & --- \\
Prompt-only RAG & 2 & 16 & 9 & 24 & no & no & 9,908 & No \\
Prompt-only RAG & 1 & 12 & 12 & 13 & no & yes & 11,079 & No \\
Prompt-only RAG & 2 & 12 & 8 & 8 & no & no & 10,482 & No \\
System configuration & 1 & 16 & 11 & 11 & no & no & 10,914 & Yes \\
System configuration & 2 & 16 & --- & --- & --- & --- & --- & --- \\
\bottomrule
\end{tabular}
\par\smallskip
\end{table*}

\noindent\textbf{Reconstruction from application requests.} In a RAG quoting case, the search exactly recovers a 16-character key. For the acknowledgment cases, we examine whether the search can recover a key that appears only in the victim's prompt. One trial returns a 13-character string containing the entire 12-character key with one extra character, while another recovers eight consecutive characters from a 12-character key. These acknowledgment cases establish that controlled reconstruction can expose private input retained by the worker even when the victim's response contains no secret.

\section{Ethics Considerations}
\MakeLinkTarget*{appendix.\thesection}
\label{sec:ethics}

\noindent\textbf{Controlled experiments.} All reported experiments ran on controlled local serving instances using synthetic secrets. A controlled experiment generated both victim and attacker requests, including the application scenarios. We did not access unrelated users' requests, responses, or network traffic. This setup allowed us to evaluate disclosure across tenant boundaries without using real users' private records.

\noindent\textbf{Responsible disclosure.} We disclosed the cross-tenant leakage findings to the vLLM and SGLang maintainers. We are awaiting a response from the vLLM community. SGLang has acknowledged the reported issue and shaped a fix.

\noindent\textbf{Publication risks and benefits.} Publishing the probe construction and acceptance oracle could lower the effort required to identify or reconstruct private text in vulnerable services. Such misuse could expose confidential user records even when tenants' KV caches are isolated. We weighed this risk against the benefit of making an overlooked isolation boundary visible to maintainers and operators. We consider publication justified by the opportunity to identify affected configurations and validate repairs, and present the attack alongside its prerequisites, measured limitations, and a tested mitigation.

\noindent\textbf{Mitigation and risk reduction.} Operators should deploy fixes that enforce tenant ownership of draft history. Until such isolation is available, they can suspend the affected history-based speculation to prevent private sequences from supplying another tenant's drafts. Withholding acceptance counters alone does not remove the SSE observation demonstrated in this paper. Longer-term prevention requires binding both corpus insertion and retrieval to authenticated tenant identities (\autoref{sec:defense}). Maintainers should also add regression tests for cross-tenant influence through acceptance metadata and streaming responses. These checks would help detect isolation regressions as drafting implementations and serving interfaces evolve.

\end{document}